\documentclass[twocolumn]{aastex702}
\usepackage{amsmath}
\usepackage{booktabs}
\usepackage{xcolor}
\usepackage{graphicx}
\usepackage{tabularx}
\usepackage{hyperref}
\hypersetup{unicode=true,colorlinks=true,citecolor=blue,linkcolor=blue,urlcolor=blue}
\newcommand{\oiii}{[O\,\textsc{iii}]}
\newcommand{\oii}{[O\,\textsc{ii}]}
\newcommand{\msun}{M_\odot}
\newcommand{\kms}{\mathrm{km\,s^{-1}}}
\shorttitle{A star formation lull and companion growth}
\shortauthors{Chen et al.}

\begin{document}
\title{Resolved gas links a star formation lull to companion growth at $z$ = 5.19}
\correspondingauthor{Bingqiu Chen, Jun Li, and He Zhao}
\author[gname=Bingqiu,sname=Chen]{Bingqiu Chen}
\affiliation{South-Western Institute for Astronomy Research, Yunnan University, Kunming 650091, China}
\email[show]{bchen@ynu.edu.cn}
\author[gname=Jun,sname=Li]{Jun Li}
\affiliation{Center for Astrophysics, Guangzhou University, Guangzhou 510006, China}
\email[show]{lijun@gzhu.edu.cn}
\author[gname=He,sname=Zhao]{He Zhao}
\affiliation{Institute of Astronomy and Physics, Inner Mongolia University, Hohhot 010021, China}
\email[show]{he.zhao@imu.edu.cn}

\begin{abstract}
Star formation in young galaxies can decline rapidly, but how these lulls relate to growth across an assembling system remains unclear. Here we combine gravitationally lensed imaging with JWST integral-field spectroscopy of a three-galaxy system at $z=5.19$. Its dominant member has a stellar mass of about $10^8\,\msun$ and contains about 90\% of the mass measured across four components, yet contributes only about 10\% of their current star formation. The two merging galaxies and a peripheral clump each have stellar masses of a few times $10^6\,\msun$. Inferred star formation histories show that the dominant member's rate averaged over the past $10\,\mathrm{Myr}$ is approximately ten times lower than its $100\,\mathrm{Myr}$ average, whereas the corresponding ratios in the smaller components are two to five. Two extended branches of ionized gas link the merging galaxies to the dominant member, and their \oiii\ centroids both show an overall shift from red to blue in this direction. This shared trend supports their interpretation as one connected gas structure. This gas structure may reflect redistribution during interactions. A pronounced lull in the galaxy containing most of the existing stars can thus accompany continued stellar growth across the system.
\end{abstract}


\section{Introduction}
Star formation in early galaxies can decline rapidly even while their surroundings continue to grow. JWST spectroscopy has identified recent declines in low-mass galaxies at $z=5.2$ and $z=7.3$ \citep{2023ApJ...949L..23S,2024Natur.629...53L}, and larger samples reveal dormant or mini-quenched systems at $z\simeq4$--$7$ (\citealp{2026A&A...705A.155C,2026arXiv260830011K}; \citealp{2026ApJ..1000L..42Y}). Such lulls can arise when feedback or changes in gas supply interrupt star formation in shallow potentials \citep{2018MNRAS.473.3717F,2024MNRAS.527.2139D}. Their relation to galaxy assembly remains uncertain: a decline in one member need not imply that stellar growth has ceased across its environment.

Interactions couple assembly to star formation by redistributing gas and altering its local availability \citep{2020NatRP...2...42V}. JWST/NIRCam imaging with model continuum subtraction reveals extended \oiii+H$\beta$ emission in an early multi-galaxy merger \citep{2025NatAs...9.1568H}, while strong lensing separates compact stellar components and diffuse light at still earlier epochs \citep{2024Natur.632..513A,2024Natur.636..332M}. Establishing how gas redistribution accompanies contrasting star formation histories requires both views. This remains difficult at stellar masses of $10^6$--$10^8\,\msun$, where faint continua and compact structure hinder the separation of members and the mapping of gas between them. Imaging alone cannot determine whether neighbouring stellar components share a coherent gas environment.

Here we combine JWST/NIRSpec integral field unit (IFU) spectroscopy with Hubble Space Telescope (HST) and JWST imaging and lens reconstructions from the Canadian NIRISS Unbiased Cluster Survey (CANUCS) \citep{2026ApJS..282....3S}. Our target is a three-galaxy system at $z=5.19$ behind MACS J0417.5$-$1154, comprising the merging pair identified by \citet{2023MNRAS.523L..40A} and MACS0417-z5BBG, whose recent decline was established by \citet{2023ApJ...949L..23S}. We measure the stellar mass and star formation budgets of its members and a peripheral clump, and trace the morphology and velocities of the connecting ionized gas. These observations place the lull in the dominant galaxy within the ongoing growth of its assembly environment.

\section{Data}\label{sec:data}
We use CANUCS imaging in three HST/ACS bands (F435W, F606W and F814W) and eight JWST/NIRCam bands (F090W, F115W, F150W, F200W, F277W, F356W, F410M and F444W) \citep{2026ApJS..282....3S}. Background-subtracted images are matched to the F444W point-spread function (PSF) on a common $0.04^{\prime\prime}$ grid. Registration corrections relative to F444W are at most $0.011^{\prime\prime}$.

The NIRSpec observations are from JWST Program 5119 (PI: Yoshihisa Asada), using the G235M/F170LP IFU configuration. We analyse the combined cube and 16 exposure-level cubes, totalling $19.45\,\mathrm{h}$. The data cover $1.661$--$3.170\,\mu\mathrm{m}$ at nominal resolving power $R\simeq1000$, with $0.1^{\prime\prime}$ spatial pixels across the approximately $3^{\prime\prime}\times3^{\prime\prime}$ IFU field. This includes the oxygen and Balmer lines used here but excludes H$\alpha$. Imaging and spectroscopy are aligned through the product world coordinate system (WCS); positional comparisons are restricted to scales of one IFU spaxel or larger.

We use archival reduced IFU products. The combined cube and all 16 exposure-level cubes record JWST pipeline version 2.0.1, CRDS version 13.1.13 and reference context \texttt{jwst\_1535.pmap}. The reduction includes reference-pixel, superbias, dark-current and non-linearity corrections, saturation and jump detection, ramp fitting, and subsequent WCS assignment, flat-fielding, path-loss correction and photometric calibration. The combined cube is constructed from 16 calibrated exposures using drizzle and pipeline outlier rejection. The exposure-level \texttt{s3d} products are already resampled. Our analysis starts from these products without repeating detector-level calibration or rebuilding the archival combined cube.

\begin{figure*}[!t]
\centering
\includegraphics[width=\linewidth,height=0.60\textheight,keepaspectratio]{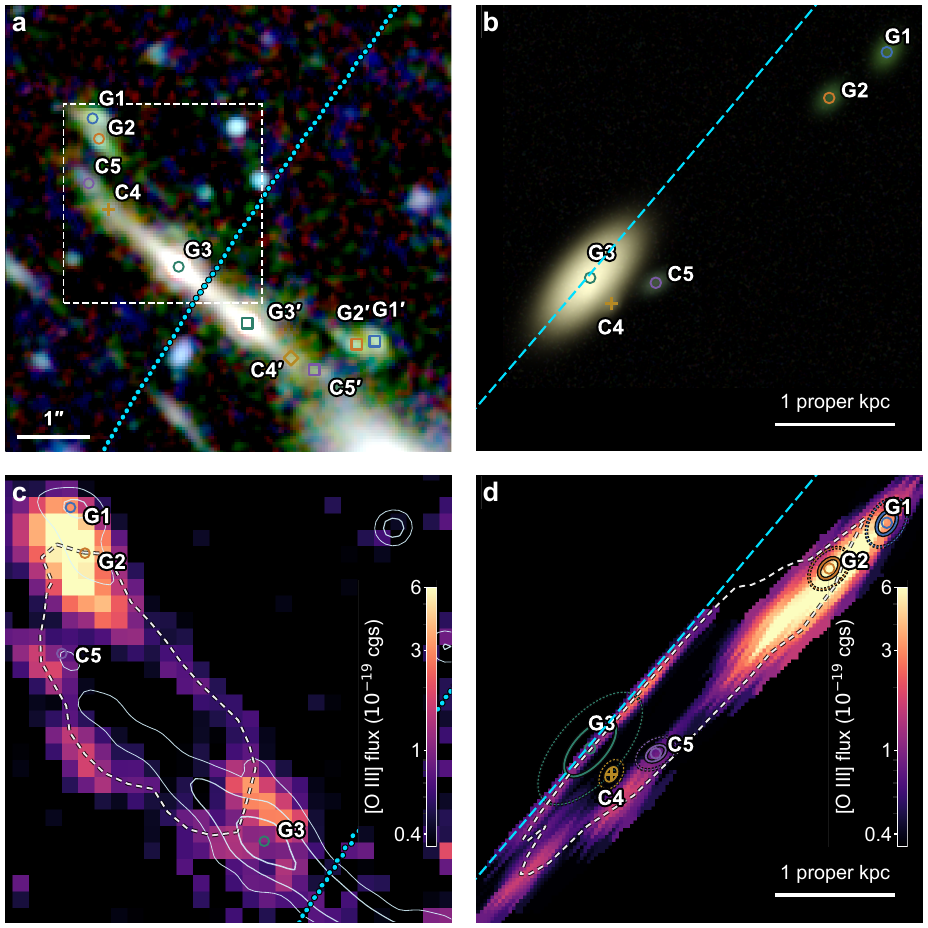}
\caption{Three galaxy members and ionized emission extending between them. a, Image-plane F444W/F277W/F150W RGB composite showing the labelled structures and their corresponding lensed counterimages, denoted by primes. The white dashed box marks the approximately \(2.7''\times2.7''\) region shown in c. b, Model-assisted source-plane F444W/F277W/F150W RGB reconstruction. c, NIRSpec \oiii\,$\lambda5007$ integrated line-flux map measured in individual spatial pixels of the resampled cube. Each colour cell represents one IFU spatial pixel, and the display is restricted to spectral $\mathrm{S/N}>1$. Contours trace the display intensity of the near-infrared photometric RGB composite. d, Source-plane \oiii\ $\lambda5007$ surface brightness expressed as flux over a $0.01\,\mathrm{arcsec}^2$ IFU-spaxel solid angle, matching the logarithmic colour scale in c. Solid and dashed ellipses show the 1$\sigma$ and 2$\sigma$ extents from the fitted morphological covariance of each component. White dashed curves in c and d indicate the two ionized-gas branches connecting the members. Cyan dotted curves in the image-plane panels a and c show the critical curves of the adopted best-fitting lens model at the source redshift. Cyan dashed curves in the source-plane panels b and d show the corresponding caustics.}
\label{fig:system}
\end{figure*}

The primary image resolves G1, G2, G3, C4 and C5, each with a primed counterimage (Fig.~\ref{fig:system}a). The model-assisted source-plane continuum reconstruction separates the compact G1--G2 pair from the extended G3, with C4 and C5 near G3 (Fig.~\ref{fig:system}b). G1 and G2 are the merging pair of \citet{2023MNRAS.523L..40A}; G3 is MACS0417-z5BBG, whose images M9.2 and M9.1 in \citet{2023ApJ...949L..23S} correspond to G3 and G3$'$ here. Stellar continua, similar nebular redshifts and connecting ionized emission identify G1, G2 and G3 as an observed association; membership in one bound halo is not established. C4 and C5 mark local continuum knots near G3 that recur across multiple bands. We suppress smooth extended light in the PSF-matched images and examine local peaks independently in the F814W/F115W/F200W/F444W and F090W/F150W/F277W combinations. Candidate peaks must exceed three times the fluctuations in blank regions and recur in the other band combination. F356W, F410M and the IFU emission-line maps do not enter the identification of continuum peak positions. C4 lies within G3's extended continuum, and its flux cannot be reliably separated from the surrounding light. We therefore include it in the integrated G3 mask, whereas C5 is measured through a separate aperture that does not overlap this mask. The C4 label identifies a reproducible local feature within G3 and makes its inclusion in the integrated measurement explicit. C5's classification as a galaxy or bound star cluster remains unresolved.

\section{Method}\label{sec:method}

\begin{figure*}[!t]
\centering
\includegraphics[width=\linewidth]{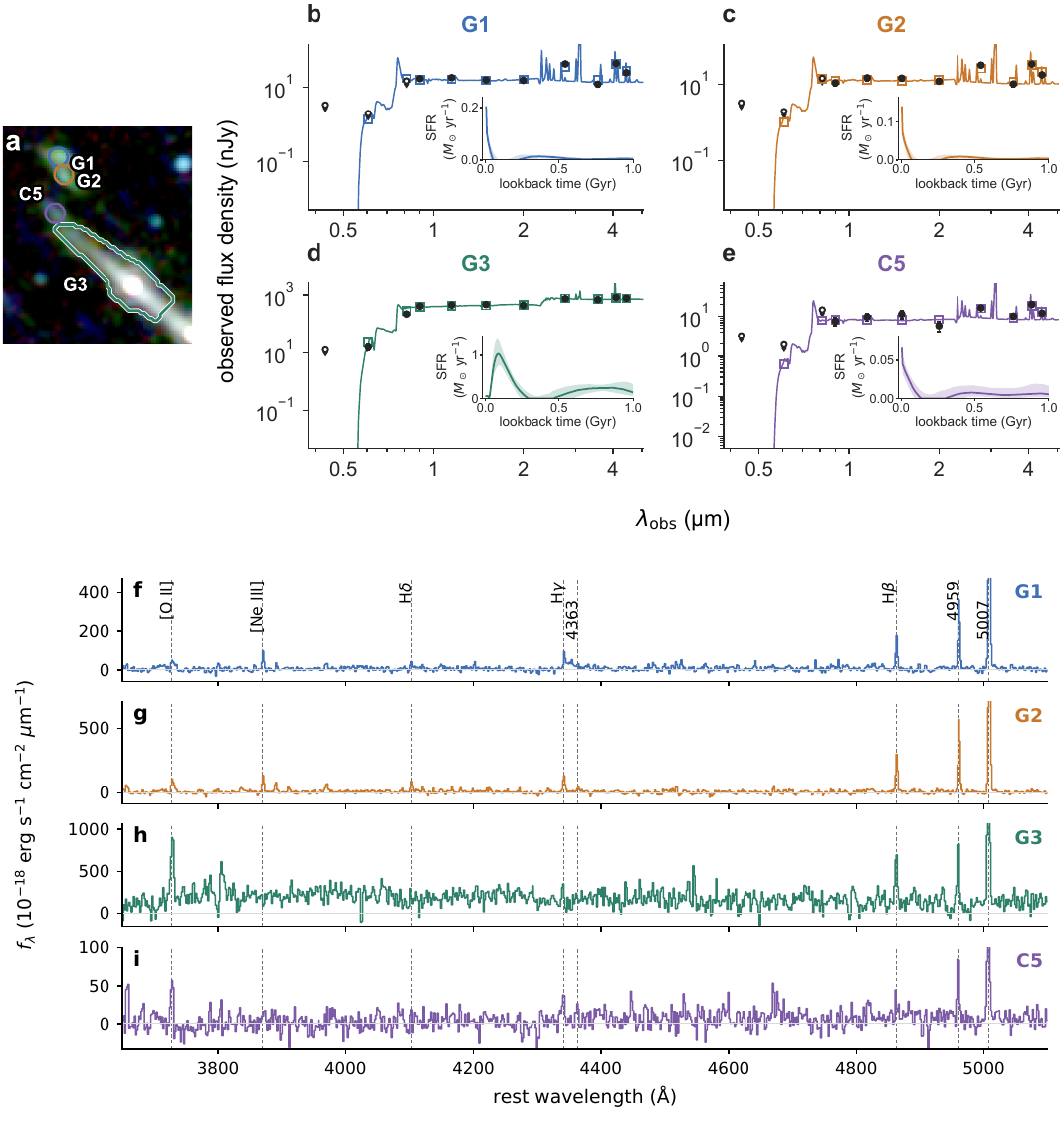}
\caption{Extraction apertures, stellar populations and integrated spectra. a, Apertures on the F444W/F277W/F150W image: $0.3^{\prime\prime}$-diameter circles for G1, G2 and C5 and a morphological mask for G3. b--e, Photometry and best-fitting spectral energy distributions (SEDs) of G1, G2, G3 and C5. Filled points have $\mathrm{S/N}\geq2$; arrows show $2\sigma$ upper limits for display only. Error bars are $1\sigma$, open squares are synthetic photometry and curves are model spectra. Insets show median star formation histories and 16th--84th percentile intervals over the last $1\,\mathrm{Gyr}$. f--i, Corresponding integrated rest-frame spectra, retaining their observed flux scales without continuum subtraction or normalization. Dashed lines mark nebular transitions, labelled in f. Masked channels are interpolated for display only.}
\label{fig:targets_sed}
\end{figure*}

We use $0.3^{\prime\prime}$-diameter apertures for G1, G2 and C5 and a fixed F356W morphological mask for G3 in both photometry and spectroscopy (Fig.~\ref{fig:targets_sed}a). The G3 mask follows the F356W host morphology template. We select pixels on the primary-image side with template values at least 1.5\% of the peak, retain the component connected to the G3 center and expand it by one $0.04^{\prime\prime}$ pixel to include the outer extended light. The final mask contains 637 pixels and covers $1.0192\,\mathrm{arcsec}^{2}$, including C4. The C5 aperture lies outside the mask without any manual exclusion of C5 from G3. Counterimages are not counted again in the integration. For G1 and G2, circular-aperture photometric fluxes and errors are doubled following \citet{2023MNRAS.523L..40A}. We have  checked the multiband growth curves of C5. Increasing the radius from $0.15^{\prime\prime}$ to $0.25^{\prime\prime}$ increases the F150W, F200W, F277W, F356W and F444W fluxes by factors of 1.57--2.11, with a factor of 2.01 in F356W. We therefore also adopt two as a common approximate aperture correction for C5. Blank-aperture scatter and a $5\%$ calibration term set the photometric errors, which incompletely capture G3's extended background covariance. Magnifications and source-plane geometry use 100 CANUCS lens realizations \citep{2026ApJS..282....3S}, with F356W-weighted effective magnifications for G3 and shared realizations for system fractions. Geometric intervals describe lens-family variation at fixed sampling paths, excluding path-selection and inter-model systematics. We adopt a flat cosmology with $H_0=70\,\mathrm{km\,s^{-1}\,Mpc^{-1}}$ and $\Omega_{\rm m}=0.3$.

We fit the 11-band spectral energy distributions (SEDs) at $z=5.1938876$ with non-parametric Dense Basis histories \citep{2017ApJ...838..127I,2019ApJ...879..116I} and Flexible Stellar Population Synthesis (FSPS) spectra \citep{2009ApJ...699..486C,2010ApJ...708...58C}, adopting a Chabrier initial mass function \citep{2003PASP..115..763C}, Calzetti attenuation \citep{2000ApJ...533..682C}, nebular emission \citep{2017ApJ...840...44B} and intergalactic absorption \citep{1995ApJ...441...18M}. Stellar and gas metallicities are tied within $-1.5\leq\log_{10}(Z/Z_\odot)\leq0.25$, with fixed $\log U=-2$. Fits retain measured fluxes for non-detections; Fig.~\ref{fig:targets_sed}b--e compares the photometry with the best-fitting model spectra. Posterior medians and 16th--84th percentiles are conditional on these population and lens models. Instantaneous rates define current star formation; $\mathrm{SFR}_{10}$ and $\mathrm{SFR}_{100}$ average over the past 10 and $100\,\mathrm{Myr}$. Ratios and system fractions use posterior draws. 

Exposure-level spectra are combined over the photometric regions (Fig.~\ref{fig:targets_sed}f--i). Before extraction, we exclude invalid data and pixels flagged as unusable. For each exposure and wavelength slice, we estimate the residual background outside the targets, neighboring sources and G3's outer emission. After rejecting outliers in these background regions, we subtract the median of the remaining pixels from the target measurements and propagate its uncertainty into the extracted spectra. For G1, G2 and C5, we extract the same aperture in each exposure and combine the spectra with inverse-variance weights. G3 extends beyond the coverage of individual exposures, so we first combine the exposures covering each sky position and then integrate over the full G3 region. Spectral errors account for measurement noise and variations among exposures, and measurements in blank regions provide a check on the noise estimates.

For velocities we fit the \oiii\ doublet with a shared centroid and width and fixed $\lambda5007/\lambda4959=2.98$; tabulated line fluxes instead use independent line fits with local continua. Detections require $\mathrm{S/N}\geq3$ and positive flux in at least $75\%$ of valid exposures (at least eight), or 12 of 16 leave-one-out reconstructions for G3. Velocities use vacuum wavelengths in the BARYCENT frame relative to the whole-cube $\lambda5007$ centroid, $z_{\rm ref}=5.1938876$. Redshift errors combine the larger of fitting and exposure-repeat errors in quadrature with a $15\,\kms$ systematic floor. We report extinction-uncorrected $R_3=F_{5007}/F_{\mathrm{H}\beta}$ and $O_{32}=(F_{4959}+F_{5007})/(F_{3726}+F_{3729})$; their errors omit full line covariance and wavelength-dependent calibration systematics.

The emission-defined branches are sampled in 32 fixed image-plane regions (Fig.~\ref{fig:kinematics}a) and mapped through each lens realization (Fig.~\ref{fig:kinematics}b), with cumulative source-plane distance measured outward from G2 along each branch. Path velocities use Gaussian spatial and squared-S/N weights for pixels with $\mathrm{S/N}\geq5$, including the same systematic floor; PSF mixing correlates adjacent samples. 

\section{Results}

\subsection{Stellar mass and star formation budgets}
Table~\ref{tab:properties} summarizes the lensing magnifications, stellar population parameters, emission-line fluxes and ratios, and spectroscopic redshifts of G1, G2, G3 and C5. Our SED fits are broadly consistent with the stellar masses and star formation rates of G1 and G2 reported by \citet{2023MNRAS.523L..40A} and the recent decline in G3's star formation inferred by \citet{2023ApJ...949L..23S}. The four measured targets show a strong mass hierarchy. G3 has $\log_{10}(M_\star/\msun)=8.27^{+0.08}_{-0.10}$, approximately 20--30 times the mass of either pair member; G1, G2 and C5 each have masses of a few times $10^6\,\msun$. The extended morphology and detected IFU continuum confirm G3's extended stellar component; its mass dominance is inferred from the SED fit and lensing correction. Its inferred mass exceeds the earlier compact-aperture BAGPIPES and Dense Basis estimates by 0.64 and $0.32\,\mathrm{dex}$, respectively \citep{2023ApJ...949L..23S}. Different spatial coverage, magnification and population modelling affect this comparison. Appendices~\ref{app:stellar_populations} and~\ref{app:hbeta_check} present controlled comparisons of stellar population models and an H$\beta$ check, respectively. Aperture, magnification and population-model choices all affect the inferred parameters, while G3's recent decline and mass dominance persist across the tested configurations.

G3 contains $89.6^{+2.2}_{-3.1}\%$ of the measured stellar mass, whereas G1, G2 and C5 contribute $89.4^{+3.2}_{-3.8}\%$ of the current star formation. Their instantaneous rates are approximately $0.23$, $0.15$ and $0.067\,\msun\,\mathrm{yr}^{-1}$, compared with $0.054\,\msun\,\mathrm{yr}^{-1}$ in G3. The specific rates differ correspondingly: approximately $12$--$30\,\mathrm{Gyr}^{-1}$ in the smaller components and $0.29\,\mathrm{Gyr}^{-1}$ in G3. Most existing stars and most ongoing stellar growth thus occupy different components.

The inferred histories, shown in the insets of Fig.~\ref{fig:targets_sed}b--e, reinforce this contrast. G3's $10\,\mathrm{Myr}$ average, $0.058^{+0.025}_{-0.019}\,\msun\,\mathrm{yr}^{-1}$, is approximately ten times below its $100\,\mathrm{Myr}$ average of $0.574^{+0.202}_{-0.169}\,\msun\,\mathrm{yr}^{-1}$. G1, G2 and C5 instead have $\mathrm{SFR}_{10}/\mathrm{SFR}_{100}$ ratios of approximately 2--5. G3 retains non-zero star formation and nebular emission, indicating a lull rather than complete quenching. 

\begin{table*}[!t]
\centering
\footnotesize
\caption{Stellar populations and spectroscopic properties. Stellar masses and star formation rates are corrected for lensing. Population and magnification intervals span the 16th--84th percentiles; line-flux, line-ratio and redshift errors are $1\sigma$. Fluxes are in units of $F_{19}=10^{-19}\,\mathrm{erg\,s^{-1}\,cm^{-2}}$ and are observed values without lensing, extinction or SED aperture corrections. Ratios are uncorrected for extinction; $\mathrm{sSFR}_{\rm inst}=\mathrm{SFR}_{\rm inst}/M_\star$, and $A_{V,\star}$ is the stellar $V$-band attenuation. Dashes indicate lines that fail the detection criteria.\label{tab:properties}}
\begin{tabular}{llcccc}
\toprule
Property & Units & G1 & G2 & G3 & C5 \\
\midrule
$\mu$ & --- & $14.8^{+1.3}_{-1.0}$ & $16.5^{+1.5}_{-1.0}$ & $72.8^{+16.0}_{-11.2}$ & $18.4^{+1.7}_{-1.3}$ \\
$\log_{10}(M_\star/\msun)$ & $\mathrm{dex}$ & $6.90^{+0.10}_{-0.07}$ & $6.78^{+0.12}_{-0.09}$ & $8.27^{+0.08}_{-0.10}$ & $6.78^{+0.29}_{-0.24}$ \\
$\mathrm{SFR}_{\rm inst}$ & $\msun\,\mathrm{yr}^{-1}$ & $0.234^{+0.034}_{-0.030}$ & $0.152^{+0.025}_{-0.021}$ & $0.054^{+0.023}_{-0.018}$ & $0.067^{+0.016}_{-0.018}$ \\
$\mathrm{SFR}_{10\,\mathrm{Myr}}$ & $\msun\,\mathrm{yr}^{-1}$ & $0.199^{+0.022}_{-0.020}$ & $0.135^{+0.017}_{-0.016}$ & $0.058^{+0.025}_{-0.019}$ & $0.064^{+0.014}_{-0.015}$ \\
$\mathrm{SFR}_{100\,\mathrm{Myr}}$ & $\msun\,\mathrm{yr}^{-1}$ & $0.039^{+0.012}_{-0.009}$ & $0.032^{+0.010}_{-0.007}$ & $0.574^{+0.202}_{-0.169}$ & $0.028^{+0.007}_{-0.008}$ \\
$\log_{10}(\mathrm{SFR}_{10}/\mathrm{SFR}_{100})$ & $\mathrm{dex}$ & $0.71^{+0.10}_{-0.13}$ & $0.62^{+0.13}_{-0.12}$ & $-0.99^{+0.10}_{-0.11}$ & $0.35^{+0.20}_{-0.17}$ \\
$\mathrm{sSFR}_{\rm inst}$ & $\mathrm{Gyr}^{-1}$ & $30.15^{+5.78}_{-7.80}$ & $25.61^{+7.95}_{-7.14}$ & $0.29^{+0.11}_{-0.09}$ & $11.60^{+10.13}_{-7.12}$ \\
$A_{V,\star}$ & $\mathrm{mag}$ & $0.33^{+0.07}_{-0.07}$ & $0.32^{+0.07}_{-0.08}$ & $0.22^{+0.09}_{-0.10}$ & $0.26^{+0.13}_{-0.13}$ \\
$\log_{10}(Z_\star/Z_\odot)$ & --- & $-0.92^{+0.16}_{-0.08}$ & $-0.91^{+0.15}_{-0.09}$ & $-1.43^{+0.11}_{-0.05}$ & $-0.77^{+0.25}_{-0.24}$ \\
$F([\mathrm{O\,II}]\,3726+3729)$ & $F_{19}$ & $1.62\pm0.44$ & $3.46\pm0.57$ & $23.77\pm1.80$ & $2.08\pm0.23$ \\
$F([\mathrm{Ne\,III}]\,3869)$ & $F_{19}$ & $1.82\pm0.21$ & $2.48\pm0.24$ & --- & --- \\
$F(\mathrm{H}\delta)$ & $F_{19}$ & $0.71\pm0.19$ & $1.57\pm0.18$ & --- & --- \\
$F(\mathrm{H}\gamma)$ & $F_{19}$ & $1.64\pm0.35$ & $2.81\pm0.17$ & $5.02\pm1.24$ & --- \\
$F([\mathrm{O\,III}]\,4363)$ & $F_{19}$ & --- & $0.83\pm0.20$ & --- & $0.55\pm0.18$ \\
$F(\mathrm{H}\beta)$ & $F_{19}$ & $3.84\pm0.24$ & $6.52\pm0.20$ & $16.03\pm1.55$ & --- \\
$F([\mathrm{O\,III}]\,4959)$ & $F_{19}$ & $8.38\pm0.20$ & $13.35\pm0.24$ & $21.74\pm1.99$ & $2.12\pm0.26$ \\
$F([\mathrm{O\,III}]\,5007)$ & $F_{19}$ & $26.05\pm0.40$ & $40.40\pm0.36$ & $67.99\pm1.30$ & $5.85\pm0.20$ \\
$R_3$ & --- & $6.78\pm0.44$ & $6.20\pm0.20$ & $4.24\pm0.42$ & --- \\
$O_{32}$ & --- & $21.31\pm5.87$ & $15.54\pm2.56$ & $3.78\pm0.30$ & $3.82\pm0.45$ \\
$z_{\rm spec}$ & --- & $5.19442\pm0.00032$ & $5.19453\pm0.00032$ & $5.19291\pm0.00032$ & $5.19276\pm0.00035$ \\
\bottomrule
\end{tabular}
\end{table*}

\begin{figure*}[!t]
\centering
\includegraphics[width=\linewidth,height=0.45\textheight,keepaspectratio]{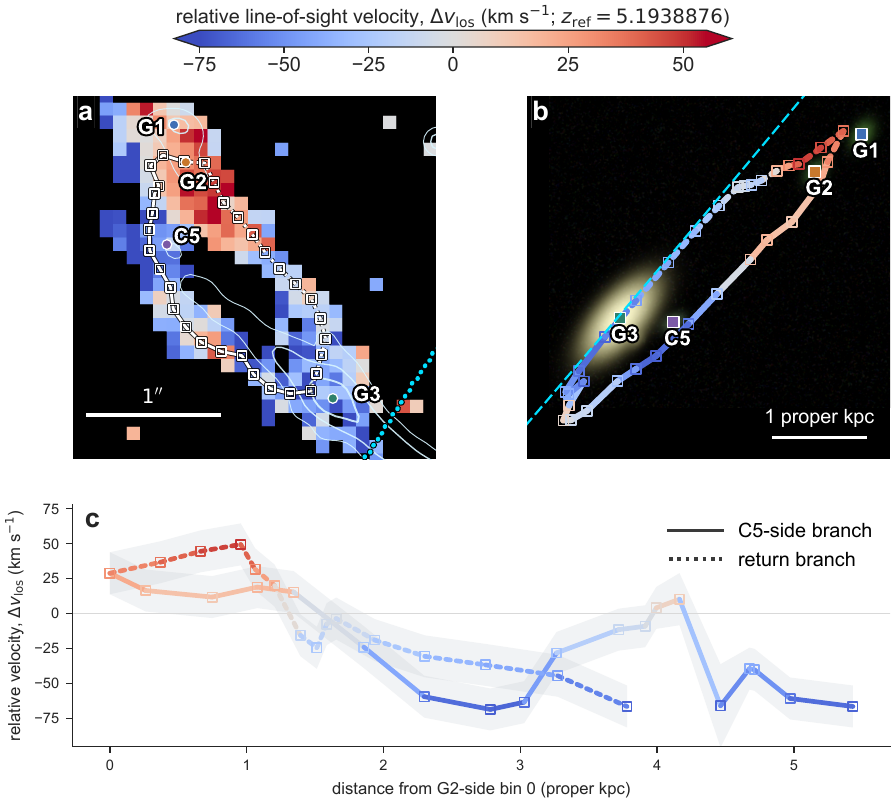}
\caption{Relative line-of-sight velocity structure of the two gas branches. a, Image-plane \oiii\ spaxel-centroid velocity map over a $2.4^{\prime\prime}\times2.4^{\prime\prime}$ region within the IFU field, restricted to spaxels with \oiii\ $\mathrm{S/N}>3$. Contours are the near-infrared isophotes of Fig.~\ref{fig:system}c. Solid and densely dotted curves mark the fixed sampling paths of the C5-side branch and the return branch, respectively, as indicated in the upper-right legend of panel c. Open squares mark the 32 fixed sampling regions used for the kinematic measurements. Throughout a--c the colour scale denotes relative line-of-sight velocity, solid and densely dotted lines distinguish the C5-side and return branches, and the colour bar above the panels applies to all three. b, Model-assisted source-plane continuum distribution and the mapped gas paths. c, Relative velocity profiles of both branches on a common source-plane distance coordinate, with grey bands showing uncertainties including the adopted systematic floor. All velocities are defined as $\Delta v_{\rm los}$ relative to $z_{\rm ref}=5.1938876$. Cyan dotted curves in a mark the image-plane critical curves, and cyan dashed curves in b mark the corresponding source-plane caustics, using the same best-fitting lens model as Fig.~\ref{fig:system}.}
\label{fig:kinematics}
\end{figure*}

\subsection{Connecting gas and coherent velocities}
The \oiii\,$\lambda5007$ emission extends beyond the stellar peaks from G2 towards G3, through C5 and around the far side of G3 (Fig.~\ref{fig:system}c,d). In the source plane it follows two curved branches, identified before the sampling paths were drawn. We call these the C5-side branch and the return branch, the latter following the opposite side of G3. Their geometry differs from the image-plane arrangement: C5 appears near G2 in the image but lies beyond the pair in the source reconstruction. G2 and G3 have a projected separation of $2.71^{+0.14}_{-0.15}\,\mathrm{kpc}$; the branches have an inner separation of $1.57^{+0.03}_{-0.03}\,\mathrm{kpc}$ and a combined traced length of $9.23^{+0.39}_{-0.38}\,\mathrm{kpc}$. Appendix~\ref{app:faint_branches} tests emission outside the bright cores and its possible contribution from PSF mixing of the bright members. These tests support a genuinely extended line-emitting component.

The image-plane velocity map shows a progression from redshifted gas near G2 to blueshifted gas towards G3 (Fig.~\ref{fig:kinematics}a), an ordering retained along both mapped source-plane paths (Fig.~\ref{fig:kinematics}b). The branch profiles in Fig.~\ref{fig:kinematics}c quantify this shared gradient: within the first $3\,\mathrm{kpc}$ outward from G2, their centroid velocities decrease overall by approximately 97 and $65\,\kms$ along the C5-side and return branches, respectively, and both cross the adopted zero point. Across the full paths, weighted centroids span approximately $-68$ to $+50\,\kms$. Local fluctuations do not erase this common ordering. The integrated target velocities likewise separate G1 and G2 ($+26$ and $+31\,\kms$) from G3 and C5 ($-47$ and $-55\,\kms$), an approximately $80\,\kms$ offset. These relative velocities are measured consistently within the IFU; the approximately $340\,\kms$ offset between our G3 redshift and the earlier Prism value \citep{2023ApJ...949L..23S} remains unresolved. Compared with the Prism results of \citet{2026arXiv260919687A}, our IFU \oiii\ velocity is about $170\,\kms$ lower for G1 and $45\,\kms$ higher for G2. These offsets may reflect differences in the spatial weighting of the lines, spatial sampling by slit and IFU spectra, or wavelength calibration. \citet{2026arXiv260919687A} also note that the G1--G2 velocity difference seen in the Balmer lines is absent from the \oiii\ doublet.

\subsection{Peripheral growth and ionization}
C5's faint stellar light coincides with gas along the C5-side branch. Its \oiii\,$\lambda5007$ flux is approximately one-tenth of G3's, while its F356W flux density is only about $1.5\%$ of G3's, using matched extraction regions before the photometric factor-of-two correction. F356W serves as a rest-frame optical continuum proxy; the approximately sixfold higher line-to-broadband contrast is consistent with the greater contribution of recent star formation inferred from C5's SED.

The oxygen ratios distinguish the nebular environments (Table~\ref{tab:properties}). G1 and G2 have $O_{32}=21.31\pm5.87$ and $15.54\pm2.56$, compared with $3.78\pm0.30$ in G3 and $3.82\pm0.45$ in C5. The pair therefore has four to six times higher $O_{32}$ than C5 despite similar stellar masses and rising recent activity. Its higher $R_3$ also indicates stronger relative emission from doubly ionized oxygen; H$\beta$ is not reliably detected in C5.

Photoionization models indicate that the pair's higher $O_{32}$ favors a higher ionization parameter when abundance, ionizing spectrum and other conditions are similar. Absolute parameters and the hardness of the ionizing spectrum require additional constraints. The branch $R_3$ values are consistent with both G3 and the pair. The return branch has $O_{32}$ consistent with G3/C5, whereas the C5-side branch has only a lower limit that does not establish whether it reaches the pair's values. Appendix~\ref{app:hbeta_check} gives the model setup and branch measurements. These ratios constrain ionization conditions, but the available diagnostics do not distinguish stellar photoionization from shock excitation.

\section{Discussion}
The resolved budgets show that a lull in the galaxy containing most of the existing stars can coexist with continued growth across its environment. Earlier spectroscopy established G3's recent decline and noted the nearby starbursting pair \citep{2023ApJ...949L..23S}. Our observations connect these contrasting phases through spatially extended gas and coherent velocity structure. This adds an environmental view to dormant and mini-quenched samples containing blue companions or disturbed morphologies \citep{2026A&A...705A.155C,2026arXiv260830011K}. Interacting low-mass galaxies also show enhanced burstiness and a higher incidence of low H$\alpha$-to-UV ratios \citep{2024MNRAS.52711372A}. Here, the declining and growing components can be distinguished within one gas-connected system, so the observed lull can be assessed against both the surrounding activity and the accumulated stellar mass.

Similar extended gas connections are seen in other high-redshift systems. \citet{2025AandA...694A..59M} used strong gravitational lensing to study D1--T1 at $z=6.14$ and detected an ionized gas bridge between its members. The cores have a projected proper separation of about $0.7\,\mathrm{kpc}$. D1, the dominant member by stellar mass, still forms stars at about $0.34\,\msun\,\mathrm{yr}^{-1}$, and its best-fitting exponentially declining history has $\tau=500\,\mathrm{Myr}$, indicating a slow decline. \citet{2025NatAs...9.1568H} identified JWST's Quintet (JQ), a merger of at least five galaxies at $z\simeq6.71$, with four members connected by extended \oiii+H$\beta$ emission. Its dominant member ELG3 lies near the star-forming main sequence, and the projected proper separation between ELG3 and ELG5 is $6.2\,\mathrm{kpc}$. In our system, the projected proper separation between G2 and G3 is $2.7\,\mathrm{kpc}$, while G3 has $\mathrm{SFR}_{10}/\mathrm{SFR}_{100}\simeq0.10$, indicating a pronounced recent lull. The dominant members of these three systems span about $2.5\,\mathrm{dex}$ in stellar mass, and the adopted SFH models and SFR timescales differ, so we compare their separations and recent activity qualitatively.
The timing of gas supply and its ability to reach star-forming regions may help explain these differences in activity. Our system may be at an intermediate stage of gas exchange, with gas near the companions and in the branches yet to replenish the star-forming reservoir of G3. Extended gas can therefore coexist with the recent lull of G3. In D1--T1, ongoing star formation may be sustained by gas retained within the members or supplied during their interaction \citep{2025AandA...694A..59M}. The main-sequence activity of ELG3 in JQ may be fueled by a gas reservoir that has not yet been depleted or by continued replenishment \citep{2025NatAs...9.1568H}.

Several processes can reshape the gas and affect the members differently in a connected system with contrasting recent activity. Tidal interactions are one possibility. Simple tidal estimates based on the current separation and stellar masses indicate that G1 and G2 weakly perturb G3's inner gas. The mutual interaction between G1 and G2 can instead disturb gas in their own outskirts. G1 and G2 have similar masses and a compact configuration. Their interaction can concentrate and compress internal gas, enhance recent activity \citep{2023MNRAS.523L..40A} and draw outer gas into extended structures. Interacting dwarfs provide examples of enhanced activity accompanied by extended gas \citep{2015ApJ...805....2S,2016MNRAS.459.1827P}. Feedback-driven outflows from G3 provide another possibility, as its recent burst can push gas to the outskirts and between the members. Ram pressure during encounters through shared gas can also strip or compress material, depending on the orbits and gas distribution \citep{2026NatAs..10.1208X,2026ApJ...998..285R}. The two extended branches may therefore contain gas drawn or stripped from the companions, material expelled by G3, or gas from its surroundings. This picture requires neither a supply from G3 to the companions nor a net transport direction set by the mass hierarchy.

G3's lull and the companion bursts can have different immediate causes. Feedback and changes in gas supply can produce bursts and short lulls in low-mass galaxies at high redshift \citep{2024Natur.629...53L,2024MNRAS.527.2139D}. For G3, gas removal by feedback after a burst about 100\,Myr ago, or gas consumption alone, can produce the current lull without an external disturbance. A study of G3's compact center proposes a radiation-driven outflow under its adopted population and lens parameters \citep{2024ApJ...964...76G}. This provides a model basis for internal regulation and allows some extended gas to originate in G3 itself. Enhanced activity in the companions can instead be associated with the G1--G2 interaction. Encounter-related changes are compatible with the timescales of the recent histories, but orbital projection and the temporal resolution of those histories limit the ordering of events. Internal regulation and interactions can act in parallel and dominate the recent evolution of different members.

G3's current lull is likely a phase in a burst cycle. Simulations show repeated bursts and lulls in low-mass galaxies at high redshift \citep{2024MNRAS.527.2139D,2025MNRAS.544..513M}. Dedicated searches at $z>4$ also identify galaxies below the main sequence that retain weak Balmer emission \citep{2026arXiv261041489L}, consistent with G3's state. Rejuvenation is also common in the nearby Universe \citep{2024PASJ...76....1T}. The shared gas environment offers a possible fuel supply. Gas originating in either the companions or earlier G3 outflows may support rejuvenation if G3 captures it and it cools. In simulations, both outflow recycling and gas transfer between galaxies contribute substantially to galaxy growth \citep{2017MNRAS.470.4698A}. As the system evolves, continued interactions may eventually lead its members to merge into a larger galaxy. Using abundance matching, \citet{2026arXiv260919687A} suggest that the system could be a progenitor of a present-day galaxy similar in mass to the Milky Way.

C5 extends the growth to G3's periphery. Its branch location, velocity near G3 and rising activity are consistent with star formation in redistributed gas, with observational precedents in high-redshift tidal structures \citep{2026A&A...707L...7R,2026arXiv260905611D}. It could instead be a pre-existing companion whose gas was compressed during the encounter. Both possibilities add young stars outside the dominant stellar body. Together with distributed growth seen in the Firefly Sparkle \citep{2024Natur.636..332M}, this system illustrates how early stellar populations can accumulate at distinct sites before subsequent assembly. Its additional temporal contrast shows why resolving the members matters: blending the active companions with G3 would obscure the decline of the component containing most of the existing stars.

\section{Summary}
Resolved imaging and IFU spectroscopy of a three-galaxy system at $z=5.19$ reveal a strong separation between accumulated mass and ongoing growth. G3 contains approximately 90\% of the measured stellar mass but contributes only about 10\% of the current star formation. Its inferred $10\,\mathrm{Myr}$-averaged rate is ten times below its $100\,\mathrm{Myr}$ average, while the smaller components have corresponding ratios of 2--5. Two extended branches of ionized gas show an overall shift from redshifted velocities near G2 to blueshifted velocities towards G3. Together with the tests of extended emission outside the bright cores, this trend supports their interpretation as one connected gas structure. Interaction-driven redistribution, feedback and changes in gas supply may shape this gas structure. Its origin, net flow direction and causal role in the activity contrast remain undetermined. A local lull can therefore accompany continued stellar growth across an assembling system.

\begin{acknowledgments}
We thank the anonymous referee for a careful reading and constructive suggestions that substantially improve the manuscript.
This work was supported by the National Natural Science Foundation of China (12322304 to B.C.; 12403026 to J.L.), the Yunnan Provincial Natural Science Foundation (202301AV070002 to B.C.), the Yunnan Revitalization Talent Support Program (B.C.) and the Guangdong Basic and Applied Basic Research Foundation (2026A1515011839 to J.L.). This research used observations from the NASA/ESA/CSA James Webb Space Telescope (JWST Program 5119, PI: Yoshihisa Asada) and the NASA/ESA Hubble Space Telescope, together with imaging products and lens models released by the CANUCS collaboration.
The data used here are available in the Mikulski Archive for Space Telescopes (MAST) through \dataset[doi:10.17909/18nv-np70]{https://doi.org/10.17909/18nv-np70} for the CANUCS imaging and \dataset[doi:10.17909/c3qw-gn73]{https://doi.org/10.17909/c3qw-gn73} for the NIRSpec observations and the calibration observations.
\end{acknowledgments}

\facilities{HST(ACS), JWST(NIRCam, NIRSpec)}

\bibliographystyle{aasjournalv7.1}
\bibliography{threebody}

\appendix
\section{Spectroscopy and spatial-mixing tests of the faint connecting gas}\label{app:faint_branches}
\setcounter{figure}{0}
\renewcommand{\thefigure}{A\arabic{figure}}

\begin{figure*}
\centering
{\includegraphics[width=0.985\linewidth]{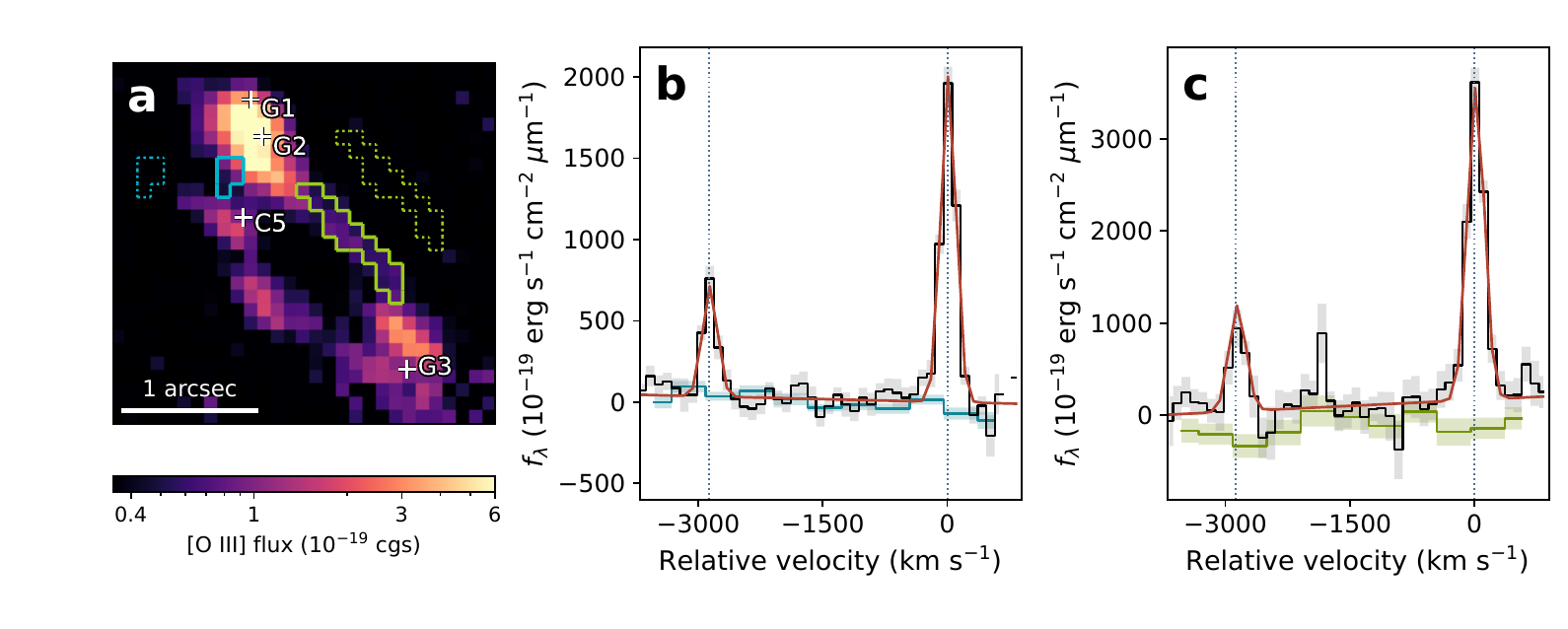}}
\caption{Extraction regions, blank controls and doublet spectra of the faint connecting gas. a, Image-plane $\lambda5007$ flux map without a signal-to-noise selection on pixels. Crosses mark the photometric centers of G1, G2, G3 and C5. Cyan and light-green solid contours enclose the C5-side and return-branch extraction regions. Dotted contours of the same colors mark blank regions of identical shape, to the left of the C5-side region and to the right of the return region. b and c, Combined spectra of the two regions. Black curves show the observations, gray shading shows the channel uncertainties at one standard deviation, and red curves show the doublet and continuum fits. The horizontal axis uses the $\lambda5007$ velocity relative to the reference redshift. Vertical dotted lines mark the expected doublet positions. Colored curves and shading show the corresponding blank spectra and their uncertainties at one standard deviation.}
\label{fig:app_branch_spectra}
\end{figure*}

Extended gas emission between the bright cores connects the three members. Establishing emission outside these cores is therefore essential to testing whether the members share an extended ionized-gas environment. We select one fixed segment on each branch, as shown in Fig.~\ref{fig:app_branch_spectra}a. The selections exclude pixels within $0.25^{\prime\prime}$ of the labeled continuum centers. The selected areas on the C5-side and return branches cover $0.05$ and $0.19\,\mathrm{arcsec}^2$, respectively. Translated regions with the same shapes and similar coverage provide blank controls, also shown in Fig.~\ref{fig:app_branch_spectra}a.

Fig.~\ref{fig:app_branch_spectra}b and c show the \oiii\ doublet spectra of the faint C5-side and return regions and their blank controls. We extract the spectra from 16 exposures, subtract the residual background and combine them. We fit the doublet with a common centroid and width and fix $\lambda5007/\lambda4959=2.98$. The faint-region $\lambda5007$ fluxes are $(4.75\pm0.23)$ and $(9.01\pm0.58)\times10^{-19}\,\mathrm{erg\,s^{-1}\,cm^{-2}}$, with integrated signal-to-noise ratios of 20.8 and 15.5, respectively. Both regions have positive line fluxes in all 16 exposures. Their centroid velocities relative to $z_{\rm ref}=5.1938876$ are $(14\pm16)$ and $(17\pm16)\,\kms$. The two plotted blank regions have fitted fluxes of $0.16\pm0.14$ and $0.25\pm0.53$ in units of $10^{-19}\,\mathrm{erg\,s^{-1}\,cm^{-2}}$, both consistent with zero. Significant line emission is therefore detected in both fixed regions outside the bright cores.

\begin{figure*}
\centering
{\includegraphics[width=0.86\linewidth]{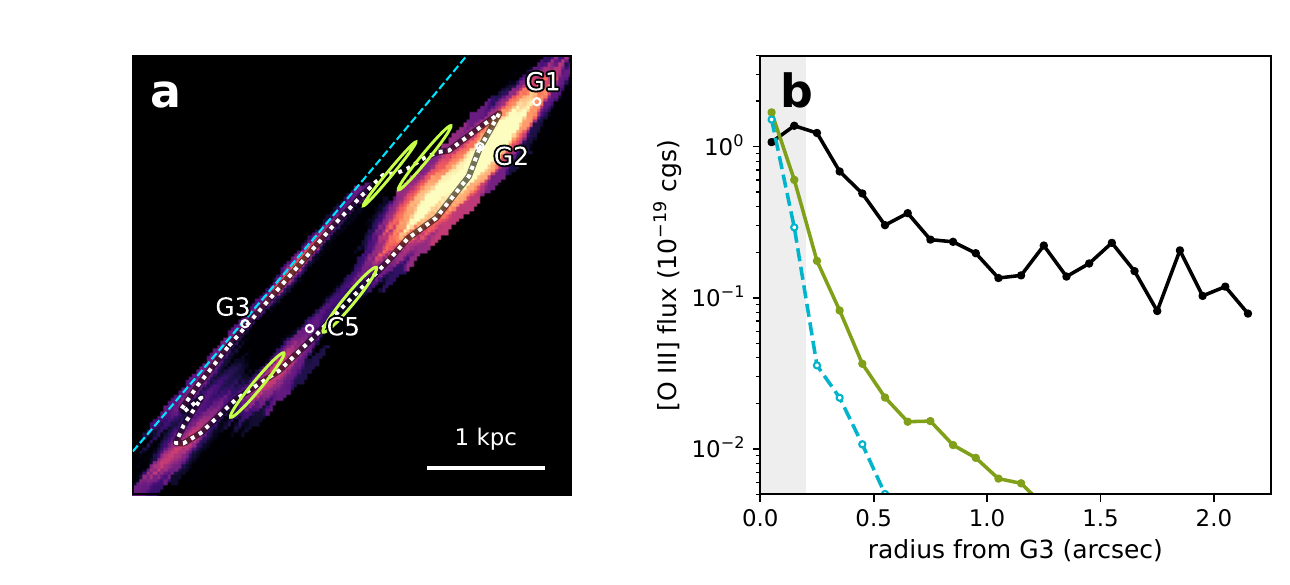}}
\caption{Local PSFs and spatial-mixing tests for the bright members. a, Green ellipses on the source-plane gas map of Fig.~\ref{fig:system}d show the local PSF core full widths at half maximum at four sampling positions, derived from the mean core covariance of five standard-star observations. White dotted curves mark the two branch paths, and cyan dashed curves mark the lens caustics. b, Median pixel flux in the $\lambda5007$ map within annuli of width $0.1^{\prime\prime}$ centered on G3. The black curve shows the observed map. The green solid and cyan dashed curves show predictions from the joint extended-continuum and point-source models, using the first empirical PSF as an example. The vertical axis gives flux per IFU spatial pixel in units of $10^{-19}\,\mathrm{erg\,s^{-1}\,cm^{-2}}$. The gray band marks the core within $0.2^{\prime\prime}$ of G3.}
\label{fig:app_psf_mixing}
\end{figure*}

After establishing the emission, we estimate how much flux from the bright cores enters the selected regions through PSF scattering. We use five G235M/F170LP observations of four standard stars from JWST Programs 1536, 1537, 1538 and 6645. We extract empirical PSFs near the observed wavelength of $\lambda5007$, rotate them to the science-image orientation and map their core shapes to the source plane using the local lens mapping. The standard-star products use pipeline version 3.0.0 and reference context \texttt{jwst\_1584.pmap}. Differences among the five observations sample the empirical PSF variation.

As shown in Fig.~\ref{fig:app_psf_mixing}a, the source-plane PSF full widths at half maximum are $0.66$--$0.84\,\mathrm{kpc}$ along the major axes and $0.04$--$0.09\,\mathrm{kpc}$ along the minor axes. The angles between the major axes and local paths are approximately $5^\circ$, $17^\circ$, $43^\circ$ and $23^\circ$ at the four positions. The source-plane resolution is therefore strongly directional, and smoothing along and across the paths varies with position. The empirical image-plane PSF core full width at half maximum is $0.17$--$0.22^{\prime\prime}$, with IFU sampling of $0.1^{\prime\prime}$. Curvature and bright knots also affect the branch cross-sections. Fits using a finite straight strip with a single intrinsic width convolved with the empirical PSF leave substantial structured residuals. The intrinsic transverse branch widths are therefore not reliably determined.

Some emission following the bright-core continuum morphology also enters the selected regions through the PSF. We quantify this contribution using two sets of line-emission templates for each bright member, one for a point source and one for the intrinsic extended continuum morphology inferred from imaging. Convolving each set with the five empirical PSFs gives ten joint model maps. Each bright component has an independently fitted non-negative amplitude, constrained only by pixels within $0.2^{\prime\prime}$ of the bright cores. The faint regions do not enter this normalization.

The predicted fractions vary with the template and PSF. Extended-continuum templates explain 21--29\% of the line-map flux in the C5-side region and 4.5--6.4\% in the return region. Point-source templates give smaller fractions of 10--15\% and 1.2--2.3\%, respectively. Fig.~\ref{fig:app_psf_mixing}b illustrates the comparison for one empirical PSF. Both models decline more steeply than the observations outside the G3 core. Across the tested continuum morphologies and PSFs, the bright members explain only a small fraction of the faint-region line flux, supporting gas emission that is more extended than the continuum.

\clearpage 
\section{Comparison of the stellar mass and recent star formation history of G3 with the literature}
\label{app:stellar_populations}
\setcounter{figure}{0}
\renewcommand{\thefigure}{B\arabic{figure}}
\setcounter{table}{0}
\renewcommand{\thetable}{B\arabic{table}}

\begin{table*}[!t]
\centering
\caption{Stellar population parameters of G3 for different apertures and models, compared with literature estimates at $\mu=72.8$}
\label{tab:matched_population_models}
{
\begin{tabular}{llccc}
\toprule
Model or reference & Aperture & $\log_{10}(M_\star/\msun)$ & $\log_{10}(\mathrm{SFR}_{10}/[\msun\,\mathrm{yr}^{-1}])$ & $\log_{10}(\mathrm{sSFR}_{10}/\mathrm{Gyr}^{-1})$ \\
\midrule
FSPS/Dense Basis & Full mask & $8.28^{+0.03}_{-0.04}$ & $-1.20^{+0.12}_{-0.17}$ & $-0.48^{+0.13}_{-0.17}$ \\
FSPS/Dense Basis &  $0.3^{\prime\prime}$ center & $7.89^{+0.02}_{-0.04}$ & $-1.55^{+0.11}_{-0.16}$ & $-0.43^{+0.13}_{-0.18}$ \\
FSPS/Dense Basis & Outskirts & $8.01^{+0.04}_{-0.07}$ & $-1.39^{+0.28}_{-0.18}$ & $-0.41^{+0.37}_{-0.18}$ \\
BPASS photometry & Full mask & $7.89^{+0.07}_{-0.05}$ & $-1.92^{+0.59}_{-1.31}$ & $-0.82^{+0.58}_{-1.34}$ \\
BPASS photometry &  $0.3^{\prime\prime}$ center & $7.50^{+0.06}_{-0.04}$ & $-2.41^{+0.68}_{-1.54}$ & $-0.91^{+0.68}_{-1.54}$ \\
BPASS photometry + Prism &  $0.3^{\prime\prime}$ center & $7.45^{+0.02}_{-0.02}$ & $<-3.12$ & $<-1.56$ \\

\midrule
\citet{2026arXiv260919687A} & $0.3^{\prime\prime}$ center\tablenotemark{a}  & $7.70^{+0.01}_{-0.01}$ & $\simeq-3.24$ & $-1.94^{+0.58}_{-1.11}$ \\
\citet{2023ApJ...949L..23S}, BAGPIPES &  $0.3^{\prime\prime}$ center & $7.40^{+0.08}_{-0.09}$ & $-1.23^{+0.20}_{-0.30}$ & $\simeq0.37$ \\
\citet{2023ApJ...949L..23S}, Dense Basis &  $0.3^{\prime\prime}$ center & $7.72^{+0.06}_{-0.07}$ & --- & --- \\
\bottomrule
\end{tabular}}
\par\smallskip
\tablenotetext{a}{The results of \citet{2026arXiv260919687A} include a factor-of-two aperture-to-total flux correction.}
\end{table*}

Studies agree on the recent decline of G3 but infer different masses and residual SFRs. Our baseline mass exceeds that of \citet{2026arXiv260919687A} by 0.73\,dex, and the median sSFRs differ by a factor of about 25. We test aperture, magnification and population-model effects, then add spectroscopic constraints. Table~\ref{tab:matched_population_models} compares refits and published results at $\mu=72.8$. Refits fix this magnification; intervals span the 16th--84th percentiles without lens uncertainty.

Magnification and aperture changes affect the mass comparison differently. Rescaling Asada's $\mu=104.7$ to 72.8 raises the mass by 0.16\,dex, whereas rescaling Strait's $\mu=43$ lowers it by 0.23\,dex. We also refit the original FSPS/Dense Basis model to photometry from the full G3 mask, the $0.3^{\prime\prime}$-diameter central aperture used by \citet{2023ApJ...949L..23S}, and the outskirts defined as the remaining mask outside that aperture. The outskirts contribute 55--61\% of the F200W, F277W, F356W and F444W light. The full-mask mass exceeds the unscaled central mass by 0.39\,dex. A smaller aperture does not remove the recent decline. The full mask, center and outskirts have $\log_{10}(\mathrm{SFR}_{10}/\mathrm{SFR}_{100})=-0.98^{+0.09}_{-0.10}$, $-0.98^{+0.06}_{-0.09}$ and $-0.72^{+0.30}_{-0.28}$, respectively. The median decline is shallower in the outskirts, but overlapping intervals, PSF mixing and differential magnification prevent a firm spatial ordering.

The comparison between the central and outer regions is also affected by differential magnification. The extended light of G3 lies close to the image-plane critical curve, and the effective magnification within the central aperture with a diameter of $0.3\,\mathrm{arcsec}$ is higher than in the remaining outer region of the full mask. Applying the global magnification to both regions would overestimate the intrinsic luminosity of the center and underestimate that of the outskirts. At fixed SED shape, the mass and SFR normalizations would change in the same directions. We calculate the global effective magnification from the F356W light distribution of G3 and use it to convert observed luminosity to intrinsic luminosity. If the young population has a higher effective magnification than this global value, dividing its observed luminosity by the global value would overestimate its intrinsic luminosity and hence its recent SFR under the same population model. A lower magnification for the young population would lead to an underestimate of the recent SFR. Changes in the critical-curve position and local lensing stretch also affect the source-plane positions of nearby gas, the branch separation and the path lengths.

To isolate population-model effects, we refit the central and full-mask photometry with BPASS and the six-bin history described by \citet{2026arXiv260919687A}, then add the public CANUCS Prism spectrum to the central fit. We use BPASS 2.2.1 binary models, a Chabrier IMF spanning $0.1$--$300\,\msun$ and Cloudy 23.01 grids \citep{2017PASA...34...58E,2018MNRAS.479...75S,2023RMxAA..59..327C}. The bins cover 0--10 and 10--30\,Myr, followed by four logarithmic bins extending to $z=20$, retaining ionizing contributions from all ages. For settings not fully specified in the literature, we adopt Calzetti attenuation, $A_V=0$--3, $\log_{10}(Z/Z_\odot)=-2$--0.30, $\log U=-4$--$-1$, equal stellar and gas abundances with $Z_\odot=0.02$, and a Student-t prior on adjacent log SFR ratios with two degrees of freedom and scale 0.3\,dex. Masses include surviving stars and remnants. Prism channels above rest-frame 1500\,\AA\ are binned to the wavelength-dependent instrumental resolution. The joint fit allows spectral normalization, a smooth color adjustment and an error scale, using binned errors because full channel covariance is unavailable.

At fixed aperture, BPASS lowers the central logarithmic mass from 7.89 to 7.50; adding Prism gives 7.45. Doubling the joint-fit normalization gives 7.75, within 0.05\,dex of Asada's rescaled 7.70. The age weighted by formed stellar mass decreases from about 418\,Myr to 106 and 58\,Myr in the photometric and joint BPASS fits. Younger populations provide the same light with less mass. Strait's models show a similar dependence, with older stars in Dense Basis raising the mass by 0.32\,dex relative to BAGPIPES. At their $\mu=43$ and central aperture, our original logarithmic mass of 8.12 remains 0.17 and 0.49\,dex above their Dense Basis and BAGPIPES values.

Matching the SFR timescale alone has little effect. The baseline $\mathrm{SFR}_{10}$ and mass medians in Table~\ref{tab:properties} give $\mathrm{sSFR}_{10}\simeq0.31\,\mathrm{Gyr}^{-1}$, about 27 times Asada's $10^{-1.94}=0.0115\,\mathrm{Gyr}^{-1}$. The BPASS joint fit instead gives one-sided 95\% limits of $\mathrm{SFR}_{10}<8\times10^{-4}\,\msun\,\mathrm{yr}^{-1}$ and $\mathrm{sSFR}_{10}<0.03\,\mathrm{Gyr}^{-1}$, consistent with Asada's low sSFR range. The Prism break and weak lines favor earlier star formation; older binary populations in BPASS allow weak emission to persist at very low recent SFR.

The mass differences thus mainly reflect spatial coverage, magnification and the age-dependent mass-to-light ratio, while residual SFRs also depend on ionizing output and spectral constraints. G3's recent decline and mass dominance persist across the tested configurations, accounting for about 90\% of the three-member mass in Asada's results and 93\% in our original configuration.

\section{Predicted and observed nebular emission}
\label{app:hbeta_check}
\setcounter{table}{0}
\renewcommand{\thetable}{C\arabic{table}}

\subsection{Predicted and observed H$\beta$ emission}

\begin{table}
\centering
\caption{Predicted and observed H$\beta$ fluxes}
\label{tab:hbeta_check}
{
\begin{tabular}{lcc}
\toprule
Target & \shortstack{Photometric model\\Median [16th--84th]} & IFU measurement \\
\midrule
G1 & 5.17 [4.74, 5.59] & $3.84\pm0.24$ \\
G2 & 3.95 [3.60, 4.30] & $6.52\pm0.20$ \\
G3 & 22.42 [16.52, 27.80] & $16.03\pm1.55$ \\
C5 & 1.87 [1.58, 2.22] & $<1.26$ \\
\bottomrule
\end{tabular}}
\par\smallskip
Fluxes are in units of $10^{-19}\,\mathrm{erg\,s^{-1}\,cm^{-2}}$.
\end{table}

We test whether the photometric fits reproduce the line strengths by comparing H$\beta$ predictions from the original FSPS/Dense Basis configuration with IFU measurements over the same sky regions. The predictions include attenuation and are compared directly with observed fluxes without an extinction correction. To match the G1, G2 and C5 apertures, we first remove the factor-of-two photometric correction, then calculate the aperture responses using the continuum morphologies and empirical imaging and IFU PSFs. G3 uses the same full mask as the photometry. We evaluate the aperture responses with five empirical PSFs and adopt their median for the baseline comparison.

Table~\ref{tab:hbeta_check} lists the predicted and measured fluxes for the four targets. The prediction is higher than the measurement for G1 and lower for G2. The predicted interval for G3 overlaps the observed uncertainty range, while the C5 prediction exceeds the observed upper limit. The original photometric models predict H$\beta$ fluxes of the same order as the measurements, but the differences in both directions show that this configuration does not precisely reproduce the line strengths of all targets. Both predictions and measurements nevertheless place G3 above the G1/G2 pair and C5 lowest in H$\beta$ flux. This similar overall pattern provides qualitative support for the recent phase of the star formation histories inferred from photometry.

\subsection{Oxygen line ratios and ionization conditions}
\label{app:oxygen_diagnostics}

To assess the constraints on ionization conditions, we compare 35 FSPS nebular models using G1's best-fitting stellar ionizing spectrum and attenuation as a common reference. The grid spans $-2\leq\log_{10}(Z_{\rm gas}/Z_\odot)\leq0$ and $-4\leq\log U\leq-1$. At $\log_{10}(Z_{\rm gas}/Z_\odot)=-1$, the $O_{32}$ values of G3/C5 are close to the prediction of 4.12 at $\log U=-2.5$. Increasing $\log U$ to $-1$ raises $O_{32}$ to 20.29, near the pair's observed range. The pair's higher $O_{32}$ therefore favors a higher ionization parameter when abundance, ionizing spectrum and other conditions are similar. This fixed-abundance sequence, however, underpredicts $R_3$. The value of 4.91 at $\log U=-1$ is below $6.78\pm0.44$ and $6.20\pm0.20$ for G1 and G2, while 3.12 at $\log U=-2.5$ is also below G3's $4.24\pm0.42$. A correspondence based on $O_{32}$ alone is thus not a joint constraint from both ratios. Abundance also changes the correspondence. At $\log U=-2$, increasing $\log_{10}(Z_{\rm gas}/Z_\odot)$ from $-1.5$ to $-0.5$ lowers $O_{32}$ from 11.12 to 4.80. This comparison fixes the ionizing spectrum and does not independently test spectral hardness, so absolute ionization parameters and their separation from hardness require additional constraints \citep{2019ARA&A..57..511K}.

The diffuse branches provide weaker line-ratio constraints. We fit H$\beta$ and \oii\ in two fixed segments outside the bright cores using the \oiii\ velocity and width. The C5-side and return branches have $R_3$ values of $4.98\pm1.42$ and $5.14\pm1.68$, respectively, consistent with both G3 and the pair. The current precision therefore does not distinguish them through $R_3$. Assuming \oii\,$\lambda3729/\lambda3726=1$ gives $O_{32}=3.87\pm0.76$ in the return branch, consistent with G3/C5. The C5-side branch has no reliable \oii\ detection. Adopting the most conservative upper limit at three times the uncertainty gives a reference lower bound of $O_{32}>4.4$. This permits a high $O_{32}$ but does not establish whether the branch reaches the G1/G2 values.

All these line-ratio constraints describe ionization conditions. The available diagnostics do not distinguish stellar photoionization from shock excitation because the data do not cover H$\alpha$ or the nearby [N~II], [S~II] and [O~I] diagnostic lines. The pair's higher $O_{32}$ therefore indicates different ionization conditions without identifying a specific excitation mechanism.

\end{document}